\documentclass[12pt,a4paper]{article}

\usepackage[margin=2.35cm,includefoot]{geometry}
\usepackage[T1]{fontenc}
\usepackage{lmodern}
\usepackage{microtype}
\usepackage{amsmath,amssymb,amsthm,mathtools}
\usepackage{booktabs,array,enumitem}
\usepackage{aliascnt}
\usepackage{hyperref}
\usepackage[nameinlink,noabbrev]{cleveref}
\hypersetup{colorlinks=true,linkcolor=blue,citecolor=blue,urlcolor=blue}
\selectfont
\setlist[itemize]{leftmargin=2em,itemsep=2pt,topsep=3pt}
\setlist[enumerate]{leftmargin=2.2em,itemsep=2pt,topsep=3pt}
\allowdisplaybreaks[2]

\newtheorem{theorem}{Theorem}[section]
\newaliascnt{lemma}{theorem}
\newtheorem{lemma}[lemma]{Lemma}
\aliascntresetthe{lemma}
\newaliascnt{proposition}{theorem}
\newtheorem{proposition}[proposition]{Proposition}
\aliascntresetthe{proposition}
\newaliascnt{corollary}{theorem}

\aliascntresetthe{corollary}
\theoremstyle{remark}
\newaliascnt{remark}{theorem}
\newtheorem{remark}[remark]{Remark}
\aliascntresetthe{remark}

\crefname{theorem}{Theorem}{Theorems}
\Crefname{theorem}{Theorem}{Theorems}
\crefname{lemma}{Lemma}{Lemmas}
\Crefname{lemma}{Lemma}{Lemmas}
\crefname{proposition}{Proposition}{Propositions}
\Crefname{proposition}{Proposition}{Propositions}
\crefname{corollary}{Corollary}{Corollaries}
\Crefname{corollary}{Corollary}{Corollaries}
\crefname{remark}{Remark}{Remarks}
\Crefname{remark}{Remark}{Remarks}

\newcommand{\F}{\mathbb F}
\newcommand{\RM}{\operatorname{RM}}
\newcommand{\wt}{\operatorname{wt}}
\newcommand{\supp}{\operatorname{supp}}
\newcommand{\C}{\mathcal C}
\newcommand{\W}{\mathcal W}

\newcommand{\ind}{\mathbf 1}

\newcommand{\PG}{\operatorname{PG}}

\newcommand{\Var}{\operatorname{Var}}
\newcommand{\E}{\mathbb{E}}

\title{\textbf{Weight Spectra and Geometric Structure of a Family of Generalized Reed--Muller Codes}}
\author{ Yueying~Lou, \footnote{School of Computer and Electronic Information/School of Artificial Intelligence,
Nanjing Normal University, Nanjing, China. Email: 232212001@njnu.edu.cn.
} \ Ziyang~Li, \footnote{School of Computer and Electronic Information/School of Artificial Intelligence,
Nanjing Normal University, Nanjing, China. Email: 262202044@njnu.edu.cn.
} \ and \ Qichun~Wang \footnote{School of Computer and Electronic Information/School of Artificial Intelligence,
Nanjing Normal University, Nanjing, China.
 Email: qcwang@fudan.edu.cn.} \footnote{Corresponding author.}}
\date{}

\begin{document}

\maketitle

\begin{abstract}
We study the weight spectrum of the generalized Reed--Muller codes $\RM_q((m-2)(q-1)+3,m)$, where $q$ is a prime power and $m\ge2$. We determine the complete weight spectra for $q=7,8$ in every dimension $m\ge2$ and settle the conjecture that the fourth nonzero weight is $q^2-2q-1$ for every prime power $q\ge7$. More generally, for $q\ge9$, we establish a structural theorem showing that every codeword of weight strictly less than $L_q$ has its support contained in an affine plane, where $L_9=90$ and $L_q=2q^2-10q-1$ for $q\ge11$. Consequently, the weight spectrum below $L_q$ is independent of the ambient dimension and coincides with the complete weight spectrum of $\RM_q(3,2)$, which we determine explicitly by classifying the affine zero counts of nonzero bivariate polynomials of total degree at most three. Furthermore, we prove that the minimum weight of a codeword whose support is not contained in an affine plane lies between $L_q$ and $2q(q-4)$ for every $m\geq 3$, thereby establishing the sharpness of the planarity threshold for $q=9$. The proofs combine parallel slicing, polynomial perturbation, moment relations, and finite-geometric arguments.

\end{abstract}

\section{Introduction and main results}
Generalized Reed--Muller (GRM) codes were originally introduced by Kasami, Lin, and Peterson in \cite{KLP} and Weldon in \cite{Wel}, and subsequently studied by Delsarte, Goethals, and MacWilliams in \cite{DGM}. They are a fundamental class of evaluation codes constructed from multivariate polynomials over finite fields and have a wide range of applications in information theory, cryptography, theoretical computer science and so on \cite{Abbe}.

Let $q = p^h$ be a prime power and let $m \ge 1$ be an integer. For an integer order $0 \le r \le m(q-1)$, the \(q\)-ary (GRM) code of order \(r\) in \(m\) variables is defined by
\[
\mathrm{RM}_q(r,m) = \left\{ (f(x))_{x \in \mathbb{F}_q^m} \;\middle|\; f \in \mathbb{F}_q[x_1,\dots,x_m],\; \deg(f) \le r,\; \deg_{x_i}(f) < q \text{ for } 1 \le i \le m \right\},
\]
where $\deg(f)$ denotes the total degree of $f$, $\deg_{x_i}(f)$ denotes its degree in $x_i$, and $(f(x))_{x \in \mathbb{F}_q^m}$ is listed according to a fixed ordering of $\mathbb{F}_q^m$. Identifying each codeword with its unique reduced polynomial representative $f$, its support and Hamming weight are given by
\[
\operatorname{supp}(f) = \{x \in \mathbb{F}_q^m : f(x) \ne 0\}, \qquad \operatorname{wt}(f) = |\operatorname{supp}(f)| = q^m - |Z(f)|,
\]
where $Z(f) = \{x \in \mathbb{F}_q^m : f(x) = 0\}$ is the affine zero set of $f$. The weight spectrum $\mathcal{W}_{q,m}$ of a code $\mathrm{RM}_q(r,m)$ is the set of all distinct Hamming weights of its codewords, including the zero weight. Let $A_i$ denote the number of codewords in $\mathrm{RM}_q(r,m)$ of Hamming weight $i$ for $0 \le i \le q^m$. The weight distribution of $\mathrm{RM}_q(r,m)$ is the sequence of frequencies $(A_0, A_1, \dots, A_{q^m})$. More precisely,
\[
\mathcal{W}_{q,m} = \{\operatorname{wt}(c): c\in\mathrm{RM}_q(r,m)\} = \left\{ i \in \{0, 1, \dots, q^m\} : A_i > 0 \right\}.
\]

For $0 \le r < m(q-1)$, write $r = a(q-1) + b$ with $0 \le a \le m-1$ and $0 \le b < q-1$. The dual code and minimum distance of $\mathrm{RM}_q(r,m)$ are given by \cite{DGM}
\begin{equation}\label{eq:dual-dist}
\mathrm{RM}_q(r,m)^\perp = \mathrm{RM}_q(m(q-1)-r-1, m), \qquad d(\mathrm{RM}_q(r,m)) = (q-b)q^{m-a-1}.
\end{equation}
The minimum-weight codewords are characterized in \cite{DGM,Led3}. We denote by $d_i$ the $i$-th nonzero minimum weight of $\mathrm{RM}_q(r,m)$.

Determining higher small weights beyond the first minimum distance requires significantly deeper structural analysis. For GRM codes $\mathrm{RM}_q(r,m)$, in \cite{Geil} the second weight was investigated via Gr\"obner bases by Geil for $r < q$ and $r > (m-1)(q-1)$, and was nearly resolved in full by Rolland in \cite{Rolland}. The codewords achieving the second weight were examined in earlier works and fully characterized by Leducq in \cite{Led1}. Subsequently, in \cite{Led2} Leducq gave a thorough description of the third weight and its corresponding codewords for orders $r = a(q-1)+b$ with $3 \le b < \frac{q+4}{3}$. Recently, in \cite{Gola1, Gola2}, Golalizadeh and Soltankhah determined the fourth weight and identified the associated codewords for $r = a(q-1)+b$ under $3 \le b < \frac{q+4}{3}$ and $0 \le a \le m-3$, while leaving the boundary regime $b = 3$ and $a = m-2$ unresolved. These results give detailed information about the first few weights.

However, the first few minimum weights alone do not describe all possible Hamming weights of codewords. This motivates the study of their complete weight spectra. For GRM codes, considerable progress has been made in determining their weight spectra. For $q=2$, the weight spectra of $\mathrm{RM}_2(m-c,m)$, for $m\ge 2c$ and \(c=3,4,5,6\) have been determined in \cite{Car1,Car2,Lou}. Moreover, partial spectrum for $\mathrm{RM}_2(m-7,m)$ has been obtained recently in \cite{Leuenberger,Wei}. Shi et al. studied weight-counting properties of cyclic codes while also determining the weight spectra of several families of $q$-ary GRM codes in \cite{SLNP}. Golalizadeh et al. studied the family $\mathrm{RM}_q((m-2)(q-1)+3, m)$ for $m \ge 2$ in \cite{GCS}. They determined the complete weight spectrum for $q=5$, obtained a partial spectrum for $q=7$. For $q\ge7$, their fourth-weight bound leaves two possibilities, $q^2-2q-2$ and $q^2-2q-1$. They proposed the latter value in \cite[Open Problem~4.7]{GCS}. More recently, in \cite{SXS}, Shi et al. investigated several further families of GRM codes and determined their complete weight spectra.

In this paper, we focus on the family of GRM codes of order $(m-2)(q-1)+3$ in $m \ge 2$ variables:
\[
\mathcal{C}_{q,m} = \mathrm{RM}_q((m-2)(q-1)+3, m).
\]
Building on \cite{GCS}, we resolve the conjecture on the fourth nonzero weight of $\mathcal{C}_{q,m}$ for all prime powers $q \ge 7$, determine the complete weight spectra for $q=7,8$ in every dimension $m\ge2$, and establish a low-weight planarity theorem for all prime powers $q\ge9$. Throughout, a codeword is called planar if its support is contained in an
affine $2$-flat. All intervals of weights or point counts denote integer intervals.

The central theme of this paper is that, within a suitable low-weight range, the spectrum of $\C_{q,m}$ is governed by two-dimensional algebraic and geometric structures, independently of the ambient dimension. For $q\ge9$, this principle takes the form of a geometric rigidity theorem: below an explicit threshold, every codeword is, up to an affine change of coordinates, the extension by zero of a word in $\RM_q(3,2)$. Conversely, every word in $\RM_q(3,2)$ extends to a word of the same weight in $\C_{q,m}$. Thus the low-weight problem in arbitrarily many variables reduces to counting affine rational zeros of bivariate polynomials of total degree at most three. The resulting spectrum reflects the geometry of line arrangements and conics, as well as the rational point counts of elliptic curves. This reduction also identifies a range of forbidden weights above $q^2$ and below the onset of nonplanar supports.

\begin{theorem}\label{thm:small-q}
Table~\ref{tab:spectra} gives the complete weight spectra of $\mathcal{C}_{q,m}$ for $q=7,8$ and $m\ge2$.
\end{theorem}

\begin{table}[htbp]
\centering
\caption{Complete weight spectra for $q=7,8$ and $m\ge2$.}
\label{tab:spectra}
\begin{tabular}{cll}
\toprule
$q$ & $\mathcal{W}_{q,2}$ & $\mathcal{W}_{q,m}$ ($m \ge 3$) \\
\midrule
$7$ & $\{0, 28, 30, 31\} \cup [34, 49]$ & $\{0, 28, 30, 31\} \cup [34, 7^m]$ \\
$8$ & $\{0, 40, 42, 43\} \cup [47, 64]$ & $\{0, 40, 42, 43, 70\} \cup [47, 64] \cup [72, 8^m]$ \\
\bottomrule
\end{tabular}
\end{table}

\begin{theorem}\label{thm:large-q}
Let $q=p^h\ge9$ be a prime power and let $m\ge2$. Set
\[
L_q=\begin{cases}
90, & q=9,\\
2q^2-10q-1, & q\ge11,
\end{cases}
\qquad b=\lfloor2\sqrt q\rfloor.
\]
Set $a=b-1$ if $h$ is odd and $p\mid b$, and $a=b$ otherwise.
Every codeword $f \in \mathcal{C}_{q,m}$ of weight strictly less than $L_q$ is planar. Consequently,
\[
\mathcal{W}_{q,m} \cap [0, L_q - 1] = \mathcal{W}_{q,2} = \{0\} \cup \{q^2 - z : z \in \mathcal{Z}_q\},
\]
where
\[
\mathcal{Z}_q = \{0, 1\} \cup [q - 2 - a, q + 1 + a] \cup [2q - 3, 2q + 1] \cup \{3q - 3, 3q - 2, 3q\}.
\]
Moreover, for $m \ge 3$, the minimum weight of a nonplanar codeword in $\mathcal{C}_{q,m}$ lies in $[L_q, 2q(q-4)]$. In particular, this minimum is $90$ for $q=9$.
\end{theorem}

The significance of \cref{thm:large-q} is that it establishes dimension independence at the level of individual codeword supports, rather than merely at the level of attainable weights. In particular, the two-dimensional spectrum determines the entire spectrum below $L_q$ for every $m\ge2$. For $q=9$, the first possible nonplanar weight is attained, whereas for $q\ge11$ the lower and upper bounds on the minimum nonplanar weight differ by only $2q+1$. The complete-spectrum results of \cref{thm:small-q} complement this structural picture by determining all attainable weights over $\F_7$ and $\F_8$, including those beyond the planar range.

The paper is organized as follows. Section \ref{sec:prelim} reviews preliminary results. Section \ref{sec:slicing} develops the parallel-slicing tools and establishes the universal initial weight gap proving that the fourth nonzero weight is $q^2 - 2q - 1$ for all $q \ge 7$. Sections \ref{sec:q7} and \ref{sec:q8} complete the spectra for $q=7$ and $q=8$, respectively. Section \ref{sec:large-q} proves Theorem \ref{thm:large-q}.  We end in Section \ref{sec:Conclusion} with conclusions.

\section{Preliminaries}\label{sec:prelim}
Let $q$ be a prime power and let $\F_q$ denote the finite field with $q$ elements.
We work with $q\ge7$ throughout, unless otherwise stated.
The GRM code $\RM_q(r,m)$ has length $q^m$, with coordinates indexed by the
elements of $\F_q^m$. Every polynomial function on $\F_q^m$ has a unique reduced
polynomial representation
\[
f(x_1,\ldots,x_m)
=
\sum_{\substack{0\le i_1,\ldots,i_m\le q-1}}
a_{i_1,\ldots,i_m}
x_1^{i_1}\cdots x_m^{i_m}.
\]
Degrees of polynomial functions refer to this reduced representative.
For $f\in\RM_q(r,m)$ and $\lambda\in\F_q$, write
$f_\lambda(x_2,\ldots,x_m)=f(\lambda,x_2,\ldots,x_m)$.
For a nonconstant affine function $\ell$, $1-\ell^{q-1}$ is the indicator of the
hyperplane $\ell=0$. An affine transformation is a map $x\mapsto xA+b$ with $A$
nonsingular. Composition with an affine transformation preserves the degree bound,
the weight, and the cardinality of the zero set.

\subsection{Duality and known low-weight classifications}
We use the description in terms of products of affine hyperplane indicators and distinct parallel linear factors in \cite{DGM,Led1}. For the code in this paper, $\C_{q,m}^{\perp}=\RM_q(2q-6,m)$.
If $H$ is an affine hyperplane and
$\supp(f)\setminus H\ne\varnothing$, multiplication by an affine equation of $H$
and \eqref{eq:dual-dist} give, for $q\ge7$,
\begin{equation}\label{eq:exterior}
  |\supp(f)\setminus H|\geq q(q-4).
\end{equation}
For a proper affine flat, apply the same argument to a hyperplane containing the
flat and avoiding one specified exterior support point. A word supported in a
$d$-flat is the extension by zero of a word in $\C_{q,d}$ when $d\ge2$. Indeed,
each fixed coordinate contributes an indicator of degree $q-1$, with the remaining
polynomial independent of that coordinate.
\begin{itemize}[leftmargin=2em]
    \item {Minimum-weight words \cite{DGM}:} A minimum word of $\RM_q(r,m)$ is affinely equivalent to a nonzero scalar times
a product of $a$ hyperplane indicators and $b$ distinct parallel linear factors.
For $2\le d\le q-1$, a minimum word in $\RM_q(d,2)$ has weight $q(q-d)$ and is
supported on $q-d$ parallel affine lines.
    \item {Second-weight words~\cite{Geil, Led1}:} For $2\le d\le q-1$, the
second nonzero weight of $\RM_q(d,2)$ is $(q-1)(q-d+1)$. For
$2\le d\le q-2$, the support of a word of minimum or second weight in
$\RM_q(a(q-1)+d,m)$ lies in a flat of codimension $a$ if $0\le a\le m-2$
\cite[Theorem~2.3]{Led1}. In particular, it is planar when $a=m-2$.
    \item {First three weights of $\mathcal{C}_{q,m}$~\cite{Geil,GCS,Led2}:} For $q\ge7$
and $m\ge2$, these weights are $q(q-3)$, $q(q-3)+2$, and $q(q-3)+3$.
\end{itemize}

\subsection{Moment relations and sumset constructions}

A finitely supported function $\lambda$ on an affine or projective space is a \emph{moment relation of order $n$} if $\sum_P \lambda(P) F(P) = 0$ for every polynomial $F$ of degree at most $n$. By duality, a word in $\RM_q(r,m)$ has vanishing affine moments up to order $m(q-1) - r - 1$.

The projective space $\PG(d,q)=(\F_q^{d+1}\setminus\{0\})/\F_q^\times$
consists of points with homogeneous coordinates $[x_0:\cdots:x_d]$.
On choosing a vector representative $v_P$ of each point, a projective relation
of order $n$ annihilates the homogeneous forms of degree $n$ evaluated at $v_P$.
Replacing $v_P$ by $c_Pv_P$ replaces its coefficient by $c_P^{-n}\lambda(P)$.
Thus a projective change of coordinates followed by a change of affine chart
preserves the support size and the moment order whenever the new hyperplane at
infinity misses the support. In particular, such a change carries a word of
$\C_{q,d}$ to a word of $\C_{q,d}$ by homogenization and \eqref{eq:dual-dist}.

The following lemmas are essential for the proofs in the subsequent subsections and will be used extensively.

\begin{lemma}[{\cite[Propositions~6.1, 6.2, 7.3, 7.5, 8.2]{Cou}}]\label{lem:couvreur}
Let $\lambda$ be a nonzero moment relation of order $n \ge 1$.
\begin{enumerate}[label=(\roman*), leftmargin=2em]
    \item $|\supp(\lambda)| \ge n + 2$, with equality only if $\supp(\lambda)$ is collinear. If $\supp(\lambda)$ is noncollinear, then $|\supp(\lambda)| \ge 2n + 2$.
    \item If $n \ge 4$, every planar noncollinear support of size at most $\min\{2n + 3, 3n - 1\}$ lies on a conic.
    \item In $\PG(3, q)$, a minimally dependent set of $2n + 2$ points with no $n + 2$ collinear points lies on a plane conic.
\end{enumerate}
\end{lemma}
\begin{proof}
For affine points, homogenize the test polynomials. We may extend scalars to the algebraic closure when applying the cited results. Multiplying the coefficients of a relation of order $n$ by the values of a form of degree $a\le n$ gives a relation of order $n-a$ supported on the points off its zero set.

For (i), the minimum size and its equality case follow from \cite[Propositions~6.1 and~6.2]{Cou}. If a noncollinear support contains $n+2$ points on a line, take a hyperplane containing that line and avoiding the remaining points off the line. The residual relation has order $n-1$ and at least $n+1$ points. Otherwise a noncollinear support has at least $2n+2$ points by \cite[Proposition~7.3]{Cou}.

For (ii), if a line contains at least $n+2$ points, its complement in the support has at most $n+1$ points. The residual relation of order $n-1$ forces equality and makes these $n+1$ points collinear, so the two lines give a conic. If no line contains $n+2$ points, \cite[Proposition~8.2]{Cou} gives a conic containing at least $2n+2$ points of the support. Multiplication by its equation would leave a relation of order $n-2$ on at most one point, so the entire support lies on the conic. Its equation can be chosen over $\F_q$ by solving the homogeneous linear equations for the coefficients. Part~(iii) is \cite[Proposition~7.5]{Cou}.
\end{proof}

If a planar noncollinear relation satisfies (ii) and has more than $q+1$ points, its support lies on two distinct $\F_q$-lines. A smooth conic has $q+1$ rational points, and a degenerate conic has at most $q+1$ unless it is the union of two distinct rational lines.

%\begin{lemma}[{\cite[Lemma~3.1]{GCS}}]\label{lem:sumset}
%For $m \ge 3$, the sumset of $q$ copies of $\mathcal{W}_{q,m-1}$ is contained in $\mathcal{W}_{q,m}$. In particular, if $[H, %q^j] \subseteq \mathcal{W}_{q,j}$ for some $j \ge 2$ with $q^j \ge 2H - 1$, then $[H, q^m] \subseteq \mathcal{W}_{q,m}$ for all $m \ge j$.
%\end{lemma}

\begin{lemma}[{\cite{SLNP}}]\label{lem:sumset}
Let $0 \le r < (m-1)(q-1)$. Then
\[
\operatorname{wt}\bigl(\mathrm{RM}_q(m(q-1)-r-1, m)\bigr) \supseteq \sum_{i=1}^{q} \operatorname{wt}\bigl(\mathrm{RM}_q((m-1)(q-1)-r-1, m-1)\bigr),
\]
where the sum on the right is a sumset of integers.
\end{lemma}
Indeed, independent words on the $q$ parallel slices may be multiplied by their
respective slice indicators and added. In particular, the sum of up to $q$ weights
in $\W_{q,m-1}$ belongs to $\W_{q,m}$ for $m\ge3$.

\section{Parallel slicing and the initial weight gap}\label{sec:slicing}

\subsection{Affine projection and planar spectra}

\begin{lemma}\label{lem:proj}
Let $f \in \mathcal{C}_{q,m}$ and let $L : \F_q^m \to \F_q^d$ ($d \ge 2$) be an affine map. The projection $g(y) = \sum_{L(x)=y} f(x)$ belongs to $\mathcal{C}_{q,d}$. Moreover, if $m \ge d$ and $\binom{w}{2} < q^d$, then $w \in \mathcal{W}_{q,m}$ if and only if $w \in \mathcal{W}_{q,d}$.
\end{lemma}

\begin{proof}
For any test polynomial $h$ of degree at most $2q - 6$, duality gives $\sum_y g(y)h(y) = \sum_x f(x)h(L(x)) = 0$, so $g \in \mathcal{C}_{q,d}$. If $L$ is chosen with a uniform random linear part, the expected number of colliding pairs in $\supp(f)$ is $\binom{w}{2} q^{-d} < 1$; hence some $L$ is injective on $\supp(f)$ and preserves weight. Conversely, multiplying a word in $\mathcal{C}_{q,d}$ by hyperplane indicators extends it by zero to $\mathcal{C}_{q,m}$ without changing its weight.
\end{proof}

\begin{theorem}\label{thm:planar}
Let $q = p^h \ge 7$, $b = \lfloor 2\sqrt{q} \rfloor$, and $a = b - 1$ if $h$ is odd and $p \mid b$, and $a = b$ otherwise. The set of affine zero counts of nonzero bivariate polynomials of total degree at most $3$ is $\mathcal{Z}_q$ as defined in Theorem~\ref{thm:large-q}. Consequently,
\[
\mathcal{W}_{q,2} = \{0\} \cup \{q^2 - z : z \in \mathcal{Z}_q\}.
\]
\end{theorem}

\begin{proof}
We classify the polynomials by their projective factorization over $\F_q$.
\begin{itemize}[leftmargin=2em]
    \item \emph{Smooth absolutely irreducible cubics.} By Hasse's bound such a curve has a rational point and is an elliptic curve with
$N=q+1-t$ projective points. Waterhouse's classification
\cite[Theorem~4.1]{Wat} gives extreme traces $\pm a$. Indeed, all traces
prime to $p$ in the Hasse interval occur, as do $\pm2\sqrt q$ for even $h$.
For odd $h$ the possible nonzero exceptional traces have magnitude $\sqrt{pq}$
with $p=2$ or $3$, which is smaller than $b$ in the range under consideration.
Consecutive occurring traces differ by at most two, including across zero
(for $p=2$ and even $h$, zero also occurs). Here $N\ge3$.
For a given curve, choose an effective rational divisor of degree three of type
$3P$, $2P+Q$, $P+Q+R$ (with distinct named points), or a closed point of
degree three. The last exists since Hasse's bounds give
$\#E(\F_{q^3})>\#E(\F_q)$. A divisor $D$ of degree three has
$\ell(D)=3$ and $\ell(D-Z)=3-\deg Z$ for every effective divisor $Z$ of
degree one or two over the algebraic closure, by Riemann--Roch.
Thus its complete linear system embeds $E$ as a plane cubic and realizes
$D$ as a line section \cite[Chapter~III]{silverman}.
Taking that line at infinity removes respectively
$1,2,3$, or $0$ rational points. The intervals $[N-3,N]$ thus cover
$[q-2-a,q+1+a]$.
    \item \emph{Singular absolutely irreducible cubics.} The normalization has $q+1$ rational points, and the unique singular point has
zero, one, or two rational preimages. Thus the projective counts are $q,q+1,q+2$.
Removing at most three points at infinity stays in the preceding interval.
    \item \emph{Conic plus line.} A smooth conic has $q+1$ projective points. An
exterior line at infinity and an exterior, tangent, or secant affine line give
$2q+1,2q,2q-1$ affine points. Taking a tangent or secant at infinity and a
secant through two remaining rational conic points gives $2q-2$ and $2q-3$.
These are all possibilities since at most two conic points lie at infinity and
at most two lie on the affine line.
    \item \emph{Remaining cases.} Three distinct rational lines give $3q$ (parallel),
$3q-2$ (two parallel or all concurrent), or $3q-3$ (a triangle).
One or two distinct rational lines give $q,2q-1$, or $2q$. A smooth conic by
itself gives $q-1,q$, or $q+1$ points. A conjugate pair of lines has at most
one rational point, giving $q$ or $q+1$ when paired with a rational line.
Three conjugate lines have a rational point only if all three are concurrent,
and then at most one. A nonzero constant and an anisotropic quadratic norm
form realize $0$ and $1$.
\end{itemize}
Combining all cases yields $\mathcal{Z}_q$.
\end{proof}

\begin{remark}\label{rem:planar-configs}
For $q=7,8$, the first three nonzero planar weights are $\{28,30,31\}$
and $\{40,42,43\}$, respectively. For every $q\ge7$, a cubic of any of
these first three weights is a product of three distinct affine linear factors,
up to a scalar, with the respective arrangements described above. Over $\F_8$,
the zero set of a weight-$47$ word is the disjoint affine union of a line and
a smooth conic with nine affine points.
\end{remark}

We also use the following quartic bound. If a degree-$e$ curve with $e\ge2$ has no rational line component, it has at most $(q+1)(e-1)$ rational points. Indeed, through a rational point on the curve take the $q+1$ rational lines. Each meets the curve in at most $e-1$ other points, and at least one line has intersection multiplicity at least two at the chosen point (the tangent at a smooth point, or any line at a singular point). Thus one saves at least one point when summing and counting the chosen point. After removing all rational line factors from a quartic, the number of affine zeros is at most $q(4-e)+(q+1)(e-1)\le3q+3$ if a residual factor of degree $e\ge2$ remains. With fewer than four distinct rational lines and no residual factor the count is at most $3q$. Hence any quartic with more than $3q+3$ affine zeros splits into four distinct rational lines.

\subsection{Empty slices and leading-part compatibility}

For a reduced polynomial $f(t, Y)$ and $\lambda \in \F_q$, write $f_\lambda(Y) = f(\lambda, Y)$ for the slice at $t = \lambda$.

\begin{lemma}\label{lem:empty-slice}
If $f_\lambda = 0$, then $t - \lambda$ divides $f$ in the ordinary polynomial ring. Dividing out $t - \lambda$ lowers the total degree by $1$ and preserves the weights of all remaining slices. If the quotient has total degree at most $d$, its coefficient of any monomial of $Y$-degree $i$ is a polynomial in $t$ of degree at most $d - i$. In particular, all slices share the same homogeneous degree-$d$ part in $Y$.
\end{lemma}

\begin{proof}
A reduced polynomial vanishes as a function if and only if it is the zero polynomial. On any slice $t = \mu \ne \lambda$, the factor $\mu - \lambda$ is a nonzero scalar. The degree bound follows directly from total degree.
\end{proof}

\begin{lemma}\label{lem:two-planes}
A word $f \in \mathcal{C}_{q,3}$ supported on $s$ prescribed parallel planes $t \in \{t_1, \dots, t_s\}$ has the form
\begin{equation}\label{eq:s-planes}
f(t, x, y) = \Big(\prod_{c \notin \{t_1, \dots, t_s\}} (t - c)\Big) \sum_{i=0}^{s-1} t^i B_i(x, y), \qquad \deg B_i \le s + 2 - i.
\end{equation}
In particular, for $s = 2$ (taken as $t = 0, 1$), any two bivariate polynomials $B$ and $B + H$ of degree at most four with the same degree-$4$ homogeneous part occur, up to nonzero scalar multiples, as slices of
\begin{equation}\label{eq:two-plane-const}
f(t, x, y) = \Big(\prod_{c \in \F_q \setminus \{0,1\}} (t - c)\Big)(B(x, y) + t H(x, y)), \qquad \deg B \le 4, \quad \deg H \le 3,
\end{equation}
with $\wt(f) = \wt(B) + \wt(B + H)$.
\end{lemma}
\begin{proof}
Apply Lemma~\ref{lem:empty-slice} to the $q-s$ empty parameters. The quotient has
$t$-degree at most $s-1$ and total degree at most $q+2-(q-s)=s+2$.
\end{proof}
\begin{lemma}\label{lem:leading-func}
Let $h(x,y)$ be reduced of degree at most $d = q - 1 + u$ ($0 \le u < q - 1$), and put $n = 2(q-1) - d$. Then $h$ has vanishing moments through degree $n-1$, and the functional
\[
\Lambda_h(T) = \sum_{(x,y) \in \F_q^2} h(x,y) T(x,y), \qquad T \in \F_q[x,y]_n,
\]
determines the homogeneous degree-$d$ part of $h$. If $\deg h = d$ and $h$ is supported on a line of direction $v \in \PG(1,q)$, then $\Lambda_h$ is a nonzero scalar multiple of evaluation at $v$; adjoining $v$ at infinity yields a projective moment relation of order $n$.
\end{lemma}
\begin{proof}
The power sums in $\F_q$ give
$\Lambda_h(x^i y^{n-i})=[x^{q-1-i}y^{q-1-n+i}]h$ for $0\le i\le n$.
Indeed, the only contributing exponent pair after multiplication is $(q-1,q-1)$.
On a line, $h$ factors as its indicator times a univariate polynomial of degree
$u$ in a line parameter. Only its leading coefficient and the leading coefficient
$T(v)$ survive summation at degree $n$. Homogenization gives the last assertion.
\end{proof}

We will also use Hermite interpolation on $\PG(1,q)$. Evaluations and first
derivatives (in local coordinates) are independent when the total multiplicity
at their distinct directions is at most $n+1$. Thus two representations of a
functional agree coefficient by coefficient if the \emph{union} of their
evaluation and derivative conditions has total multiplicity at most $n+1$.
In particular, two representations of multiplicity at most two each may be
compared in this way when $n\ge3$.

If slice parts of degree $d$ vary polynomially in $t$ with degree at most $j$, let $k$ be the number of marked line slices, including any of degree less than $d$. Each nonzero marked value of the leading functional is a scalar multiple of evaluation at its line direction. When $j+2\le n+1$, at most $j+1$ directions occur, since $j+2$ independent evaluations cannot lie in the span of $j+1$ coefficient vectors. Extracting each direction's coefficient gives a nonzero polynomial of degree at most $j$, with at least $k-j$ nonzero marked values. Thus each occurring direction accounts for at least $k-j$ marked slices, with zero values counted among the roots.

\begin{lemma}\label{lem:intersecting-planes}
Let $h(x, y, Z)$ have degree at most $q - 1 + u < 2(q - 1)$ and support contained in $\{x = 0\} \cup \{y = 0\}$. Then
\[
h(x, y, Z) = (1 - x^{q-1}) P(y, Z) + (1 - y^{q-1}) Q(x, Z), \qquad \deg P, \deg Q \le u.
\]
For two parallel hyperplanes, dividing out the $q - 2$ empty-slice factors leaves a quotient of degree at most $u + 1$.
\end{lemma}

\begin{proof}
Expand $h$ in the filtered bases $\{1,x,\ldots,x^{q-2},1-x^{q-1}\}$ and
$\{1,y,\ldots,y^{q-2},1-y^{q-1}\}$. The component without either indicator
vanishes on $(\F_q^\times)^2$ for every $Z$ and has degree at most $q-2$ in
each of $x,y$, so it is zero. The product of both indicators exceeds the
degree bound. The parallel case follows from Lemma~\ref{lem:empty-slice}.
\end{proof}

For $q=8$, let $g(t,x,y)$ have total degree at most $q+1$ and consider its noncollinear slices of weights $2q-6$ or $2q-5$. Their order-$q-4$ relations lie on pairs of lines by Lemma~\ref{lem:couvreur}(ii). The common leading functional acts on binary forms of degree $q-3$. On two intersecting lines its representation is a sum of the two directional evaluations, with coefficients proportional to the quadratic leading coefficients of the two line words. Both coefficients are nonzero at weight $2q-6$, since otherwise the two line weights sum to at least $(q-2)+(q-1)$ and at most two points are lost at the intersection.

On parallel lines $x=p,r$, division by the $q-2$ empty-line factors leaves degree at most three. The $y^3$ coefficient is nonzero at either weight, since otherwise the slice has at least $2(q-2)$ points. The two restrictions have nonzero opposite cubic coefficients, by the derivative of $x^q-x$. The functional is a combination of evaluation and first derivative at the direction of the two lines: monomials divisible by $x^2$ give zero, and the moment of $xy^{q-4}$ is a nonzero multiple of $p-r$. Hermite interpolation distinguishes any two of these representations. Thus, if one of the specified slices has weight $2q-6$, all the specified slices have the same pair of directions with multiplicity. For parallel directions each such slice has degree at most three along the common direction. For distinct directions, choose axes so the lines in the slice at $t$ are $x=p_t$ and $y=r_t$. The slice has the form $(1-(x-p_t)^{q-1})P_t(y)+(1-(y-r_t)^{q-1})Q_t(x)$, where $P_t,Q_t$ have degree at most two. Write $p_2$ and $q_2$ for their fixed nonzero quadratic coefficients. The coefficients of $x^{q-2}y^2$ and $x^2y^{q-2}$ are $(q-1)p_t p_2$ and $(q-1)r_t q_2$, respectively. Since they are affine functions of $t$ by the degree bound on $g$, the two families of lines lie in two fixed affine planes.

\subsection{The initial weight gap}

Throughout this subsection, set $Q = q - 1$ and assume $q \ge 7$. We adapt the polynomial perturbation method of Erickson~\cite{Eri74}.

\begin{lemma}\label{lem:perturb}
Let $s = (d - 1)Q + b$ with $d \ge 2$ and $1 \le b \le 3$. Let $F=(1-y^Q)A(Z)$ and $G(y,Z)$ be reduced. Suppose $F$ has actual degree $s$ and $G$ has degree at most $s - l$ ($1 \le l \le Q$) and is not supported on $y = 0$. Then $\wt(F + G) \ge q - b + l$, except possibly when $l = 1$ and $F + G$ is supported on a single hyperplane $y = c \ne 0$.
\end{lemma}

\begin{proof}
Let $E$ be the set of nonzero $y$-values on which $G$ vanishes, and set $\nu = |E|$, $u = Q - \nu \ge 1$, and $j = l + \nu$. In the ordinary polynomial ring, write
\[
G(y, Z) = \Big(\prod_{\lambda \in E} (y - \lambda)\Big) (A_0(Z) + y A_1(y, Z)),
\]
where $\deg A_0 \le s - j$ and $\deg A_1 \le s - j - 1$. In $d - 1$ variables, any nonzero polynomial of degree at most $s - i$ has weight at least $\max\{1, i - b + 1\}$ by~\eqref{eq:dual-dist}.
\begin{itemize}[leftmargin=2em]
    \item If $(F+G)|_{y=0} \ne 0$ and $j \le Q$, all $u + 1$ active slices have weight at least $\max\{1, j - b + 1\}$, giving total weight at least $(u + 1)\max\{1, j - b + 1\} \ge j + u - b + 1 = q - b + l$. If $j > Q$, the slice $y = 0$ has actual degree $s - Q$ and weight at least $q - b$, while the $u$ nonzero slices give at least $u(j - b + 1) \ge l$ since $u(j - b + 1) - l = (u - 1)(l - u) + u(q - b - 1) \ge 0$.
    \item If $(F+G)|_{y=0} = 0$, then $\deg A_0 = s - Q$ forces $j \le Q$. For $j < Q$, the $u$ active slices give at least $u \max\{1, j - b + 2\} \ge q - b + l$. For $j = Q$, we have $u = l$ and weight at least $l(q - b) \ge q - b + l$ whenever $l \ge 2$; for $l = 1$, only one nonzero slice is active. \qedhere
\end{itemize}
\end{proof}

\begin{lemma}\label{lem:gap-aux1}
Every word $h \in RM_q((D - 1)Q, D)$ with $\wt(h) > q$ satisfies $\wt(h) \ge 2q - 2$.
\end{lemma}

\begin{proof}
Induct on $D$ (for $D = 1$, $RM_q(0,1)$ has weights $0$ and $q$). If a parallel family has $1 \le a \le q - 2$ empty slices, removing them gives slice weight at least $a + 1$, so $\wt(h) \ge (q - a)(a + 1) \ge 2q - 2$. If $q - 1$ slices are empty, apply induction to the sole nonempty slice.

Otherwise, every hyperplane in the family meets $\supp(h)$. If at most one slice is a singleton, $\wt(h) \ge 2q - 1$. If $2 \le N \le Q$ slices are singletons, the fiber moments $\sum_Z h(t, Z)$ and $\sum_Z Z_i h(t, Z)$ are respectively constant and affine in $t$. Thus all singletons have the same nonzero value $c$ and lie on an affine graph. After an affine shear placing this graph at $Z = 0$, subtracting $G = c \prod_i (1 - Z_i^Q)$ and dividing out the $N$ singleton parameters leaves a quotient of degree at most $(D - 1)Q - N$. Each remaining slice has weight at least $N + 1$ before restoring $G$, so $\wt(h) \ge N + (q - N)N \ge 2q - 2$.
\end{proof}

\begin{lemma}\label{lem:align}
Let $g(t, Y)$ have $e \ge 2$ slice variables and degree at most $(e - 1)Q$. One affine coordinate change fixing $t$ makes all weight-$q$ slices identical.
\end{lemma}

\begin{proof}
Each weight-$q$ slice is a nonzero constant on an affine line~\cite{DGM}. Choose $Y_j$ nonconstant on one such line; the moment $\sum_Y Y_j^Q g(t, Y)$ is constant in $t$, forcing all weight-$q$ slices to share the same nonzero value $c$ and parameter $v = Y_j$. Writing $Y_i = a_i(t)v + b_i(t)$ on these lines, the moments with multipliers $Y_j^{Q-1}Y_i$ and $Y_j^Q Y_i$ show that $a_i$ is constant and $b_i$ is affine in $t$. Replacing $Y_i$ by $Y_i - a_i Y_j - b_i(t)$ aligns all such slices.
\end{proof}

\begin{lemma}\label{lem:many-empty}
Let $m \ge 3$ and $q \ge 7$. If a nonzero word $f \in \mathcal{C}_{q,m}$ has $n$ empty slices in some parallel family with $3 \le n \le q - 2$, then either $f$ is planar or $\wt(f) \ge B_q := \min\{2q(q - 4), q + 2(q - 4)(q - 1)\}$.
\end{lemma}

\begin{proof}
For $4 \le n \le q - 2$, dividing out the $n$ empty-slice factors leaves degree at most $(m-3)Q + (q+2-n)$, so $\wt(f) \ge q(q - n)(n - 2) \ge 2q(q - 4)$. For $n = 3$, the quotient $g$ has degree at most $(m-2)Q$. Let $N$ be the number of active slices of minimum weight $q$. Lemma~\ref{lem:gap-aux1} gives $\wt(f) \ge 2(q-3)(q-1)$ for $N = 0$ and $\wt(f) \ge q + 2(q-4)(q-1)$ for $N = 1$. If $N = q - 3$, Lemma~\ref{lem:align} places $\supp(f)$ in one plane. If $2 \le N \le q - 4$, align the $N$ minimum slices to a common word $G$, subtract $G$, and factor out their $N$ parameters; the remaining $q - 3 - N$ active slices have weight at least $(N + 1)q - q = Nq$, giving $\wt(f) \ge Nq(q - 2 - N) \ge 2q(q - 4)$.
\end{proof}

\begin{proposition}\label{prop:initial-gap}
For every prime power $q \ge 7$ and every $m \ge 2$,
\[
\mathcal{W}_{q,m} \cap [1, q^2 - 2q - 2] = \{q(q - 3), q(q - 3) + 2, q(q - 3) + 3\},
\]
and the fourth nonzero weight of $\mathcal{C}_{q,m}$ is $q^2 - 2q - 1$.
\end{proposition}

\begin{proof}
Set $M = q(q-3)$, $T = q^2 - 2q - 2$, and $U = T + 1$. By Theorem~\ref{thm:planar}, $U \in \mathcal{W}_{q,2}$ (from $2q+1 \in \mathcal{Z}_q$), and extension by zero preserves $\{M, M+2, M+3, U\}$ for all $m \ge 2$.

Suppose a further weight $w\le T$ occurs in the least possible dimension
$m\ge3$. Its support affinely spans $\F_q^m$, by the flat restriction in Section~2.1.
Choose a parallel family with $n$ empty slices and write $f=P_n(t)g(t,Y)$.
Since $B_q>T$, Lemma~\ref{lem:many-empty} gives $n\le2$. Put $b=3-n$,
$s=(m-2)Q+b$, and $v=q-b$. Each active slice of $g$ has weight at least
$v$, and at least one has weight $v$ since $(q-n)(v+1)>T$. This minimum
slice has degree exactly $s$ and is supported on a line. Choose a
hyperplane $y=0$ containing it within the slice space and write $Y=(y,Z)$.
Order the active parameters $\lambda_{n+1},\ldots,\lambda_q$ by increasing
weight, with the chosen minimum first. Let $l=k-n\ge1$ be the number of
initial active slices supported on $y=0$. The full span gives $k<q$. We claim
\begin{equation} \wt(g_{\lambda_{k+1}})<q-3+k.\label{eq:gap-claim}\end{equation}
Otherwise the ordering gives
\[
 w\ge(q-n)v+l(q-n-l)\ge M+n(3-n)+q-n-1\ge U,
\]
which proves the claim for all three values of $n$.

Write $g=(1-y^Q)A(t,Z)+B(t,y,Z)$ with $\deg_y B<Q$. On the first $l$
active slices, uniqueness of the reduced representation gives $B=0$.
Thus their factors divide $B$, and $B_{\lambda_{k+1}}$ has degree at most
$s-l$. The degree-$s$ part of the first minimum slice contains a term
$y^Q Z^\alpha$ with $|\alpha|=s-Q$. Its coefficient is constant in $t$
by Lemma~\ref{lem:empty-slice}. Hence $(1-y^Q)A_{\lambda_{k+1}}$ has actual
degree $s$, as required in Lemma~\ref{lem:perturb}.
That lemma gives weight at least $q-b+l=q-3+k$, contrary to
\eqref{eq:gap-claim}, unless $l=1$ and the next slice is supported on $y=c\ne0$.
In that case the shear
$y\mapsto y-c(t-\lambda_{n+1})/(\lambda_{n+2}-\lambda_{n+1})$
aligns the two slices. Their weights and the order of the parameters are
preserved. Repeating the argument gives $l\ge2$ and eliminates the exception.
\end{proof}

\section{The weight spectrum over \texorpdfstring{$\F_7$}{F7}}\label{sec:q7}

\begin{proposition}\label{prop:q7-const}
For every $m \ge 2$, $\{0, 28, 30, 31\} \cup [34, 7^m] \subseteq \mathcal{W}_{7,m}$.
\end{proposition}

\begin{proof}
Theorem~\ref{thm:planar} gives $m = 2$. In dimension $3$, two independent cubic slices yield $56 = 28 + 28$ and $[58, 98]$ (since $\{28, 30, 31\} + \{28, 30, 31\}$ covers $\{56, 58, 59, 60, 61\}$, while $28 + [34, 49]$ and $[34, 49] + [34, 49]$ cover $[62, 98]$). For $2 \le k < 7$, adding a slice of weight $0, 28,$ or $49$ extends $[58, 49k]$ to $[58, 49(k+1)]$.

To obtain the seven weights $50,51,52,53,54,55,57$ left undecided in \cite[Theorem~3.4]{GCS}, use the two-plane construction~\eqref{eq:two-plane-const}. Taking $B=x(x-1)y(y-1)$ and $H=0$ gives two slices of weight $(7-2)^2=25$ and hence weight $50$. Setting $B(x) = x(x-1)(x-2)(x-3)$ (of weight $21$, with values $0, 0, 0, 0, 3, 1, 3$ at $x = 0, \dots, 6$), Table~\ref{tab:q7} lists $H(x,y)$ and the fiber zero counts $\#\{(x,y) \in \F_7^2 : B(x) + H(x,y) = 0\}$, which follow directly from quadratic and cubic residues in $\F_7$. Lemma~\ref{lem:sumset} and extension by zero complete the proof.
\end{proof}

\begin{table}[htbp]
\centering
\caption{Two-plane constructions over $\F_7$ with $B(x) = x(x-1)(x-2)(x-3)$.}
\label{tab:q7}
\begin{tabular}{ccl}
\toprule
$\wt(f)$ & $H(x,y)$ & Zero count $\#\{B + H = 0\}$ \\
\midrule
$51$ & $x(1+2x)y$ & $2 \cdot 7 + 5 = 19$ \\
$52$ & $2(1+y^3)$ & $4 \cdot 3 + 2 \cdot 3 = 18$ \\
$53$ & $x(6+y^2)$ & $7 + 3 \cdot 2 + 2 + 0 + 2 = 17$ \\
$54$ & $x(1+3y^2)$ & $7 + 3 \cdot 2 + 1 + 2 + 0 = 16$ \\
$55$ & $3(1+y^3)$ & $4 \cdot 3 + 3 = 15$ \\
$57$ & $xy$ & $7 + 6 = 13$ \\
\bottomrule
\end{tabular}
\end{table}

Combining Propositions~\ref{prop:initial-gap} and~\ref{prop:q7-const} establishes Theorem~\ref{thm:small-q} for $q = 7$.

\section{The weight spectrum over \texorpdfstring{$\F_8$}{F8}}\label{sec:q8}

\subsection{Constructions}

\begin{proposition}\label{prop:q8-const}
For every $m \ge 3$, $\{0, 40, 42, 43\} \cup [47, 64] \cup \{70\} \cup [72, 8^m] \subseteq \mathcal{W}_{8,m}$.
\end{proposition}

\begin{proof}
Theorem~\ref{thm:planar} covers weights up to $64$. In dimension $3$, two independent cubic slices give $80 = 40 + 40$ and $[82, 128]$, which extends to $[82, 512]$ by adding slices of weight $0, 40,$ or $64$.

Write $\F_8 = \F_2(a)$ with $a^3 = a + 1$, $r = a + 1$, $U = \{0, 1, a, a+1\}$, and define
\[
A(x) = x(x+1)(x+a), \qquad B_0(x) = A(x)(x+a+1), \qquad B_1(x,y) = A(x)y.
\]
Here $\wt(B_0) = 32$, $\wt(B_1) = 35$, and the additive polynomial $B_0$ vanishes on $U$ while taking the value $r$ on $a^2 + U$. Using~\eqref{eq:two-plane-const}, Table~\ref{tab:q8} realizes weights $70, 72, 74, 76, 77, 78, 79, 81$ (checked via fiber counting using $\operatorname{Tr}(y) = 0 \iff y \in \{0, a, a^2, a^4\}$).

\begin{table}[htbp]
\centering
\caption{Two-plane constructions over $\F_8$ using~\eqref{eq:two-plane-const}.}
\label{tab:q8}
\begin{tabular}{cccl}
\toprule
$\wt(f)$ & $B(x,y)$ & $H(x,y)$ & Zero count $\#\{B + H = 0\}$ \\
\midrule
$70$ & $B_1$ & $0$ & $29$ \\
$72$ & $B_0$ & $x + x^3$ & $24$ \\
$74$ & $B_0$ & $x(x+1)y$ & $22$ \\
$76$ & $B_0$ & $y + a y^3$ & $20$ \\
$77$ & $B_1$ & $a^4 y$ & $22$ \\
$78$ & $B_0$ & $x(y + y^2)$ & $18$ \\
$79$ & $B_1$ & $x y^2$ & $20$ \\
$81$ & $B_0$ & $x(1 + y)$ & $15$ \\
\bottomrule
\end{tabular}
\end{table}

For weights $73$ and $75$, we sum two cubic words on intersecting planes $(1 - x^7)P(y,z) + (1 - y^7)Q(x,z)$:
\begin{itemize}[leftmargin=2em]
    \item Weight $73$: $P = (y+1)z(z+1)$ and $Q = a^{-1}(x+a)z(z+1+x)$.
    \item Weight $75$: $P = z(z+1)(z+a+y)$ and $Q = z(z+1+x)(z+a+a^2 x)$.
\end{itemize}
In both cases, $\wt((1-x^7)P) = 42$ (parallel pair plus transversal) and $\wt((1-y^7)Q) = 43$ (triangle). Their restrictions to $x = y = 0$ agree and have $2$ and $3$ roots, respectively; canceling the $6$ and $5$ common nonzero values in characteristic $2$ yields weights $85 - 12 = 73$ and $85 - 10 = 75$. Lemma~\ref{lem:sumset} extends $[72, 512]$ to all $m \ge 3$ as in Proposition~\ref{prop:q7-const}.
\end{proof}

\subsection{Exclusions in three variables}

\begin{proposition}\label{prop:q8-m3}
Every word in $\mathcal{C}_{8,3}$ of weight less than $64$ is planar. Every nonplanar word of weight $64$ is invariant under translations along a nonzero direction. No weight in $R_8 = \{65, 66, 67, 68, 69, 71\}$ occurs.
\end{proposition}

\begin{proof}
Let $f \in \mathcal{C}_{8,3}$ have weight $w \le 71$.

By Theorem~\ref{thm:planar}, planar words have no weight in $R_8$ and already satisfy the proposition. We may therefore assume that $f$ is nonplanar.

In any parallel family $t = \text{const}$ with $s$ occupied planes, divide out the $8 - s$ empty-plane factors by Lemma~\ref{lem:empty-slice} to obtain $g(t,x,y)$ of degree at most $d = s + 2$ with a shared homogeneous degree-$d$ part. Call a nonempty collinear slice a \emph{line slice}.

\medskip
\noindent\textbf{Step 1: $s \le 5$ occupied planes.}
For $2 \le s \le 5$, the first two nonzero slice weights of $RM_8(d, 2)$ are $8(8-d)$ and $7(9-d)$. If a minimum slice occurs, choose its normal coordinate $x$ and let $k$ count active slices independent of $y$. 

The coefficients of the positive powers of $y$ in $g(t,x,y)$ vanish as polynomials in $x$ at those $k$ parameters. Hence each coefficient is divisible by the product of the $k$ parameter factors. On any remaining slice of $y$-degree $j\ge1$, the nonzero coefficient of $y^j$ has $x$-degree at most $d-k-j$. It is nonzero on at least $8-d+k+j$ fibers, each of weight at least $8-j$. Since $j\le d-k$, this slice weighs at least $(8-d+k+j)(8-j)\ge8(8-d+k)$.

For $1 \le k < s$, this yields $w \ge 8\{s(6-s) + k(s-k)\} \ge 72$. For $k = s$, $f$ is invariant along $y$, and for $w < 64$ its base has at most $7$ points and is collinear by Lemma~\ref{lem:couvreur}(i).

If no minimum slice occurs, the lower bounds for $s = 2, 3, 4, 5$ are $70, 84, 84, 70$, leaving only $w=70,71$ for $s=2$ or $s=5$. We exclude $71$.
\begin{itemize}[leftmargin=2em]
    \item For $s=2$ and $w=71$, the slice weights $35,36$ give $29,28$ zeros. The quartic bound above forces both to split into four distinct rational lines. The common degree-$4$ part fixes the multiset of their directions. An arrangement with $29$ zeros consists of three parallel lines and a transversal, or four concurrent lines of distinct directions. The first multiset always gives $29$ points, whereas four distinct directions give $29,27$, or $26$, according as there is a quadruple point, a triple point, or neither. Thus $28$ and $29$ cannot occur for the same leading part.
    \item For $s=5$ and $w=71$, the slices have weights $14,14,14,14,15$. Their supports are noncollinear and lie on pairs of lines by the consequence of Lemma~\ref{lem:couvreur}(ii) at order $6$. Parallel lines give weight $14$ or $16$, while intersecting lines give $14$ (equal nonzero coefficients) or $15$ (distinct nonzero coefficients). At weight $14$, the leading part has a rational zero direction in both arrangements. It has none at weight $15$. The slices cannot share their degree-$7$ part.
\end{itemize}

\medskip
\noindent\textbf{Step 2: Support on two intersecting planes.}
By Lemma~\ref{lem:intersecting-planes}, $f = (1-x^7)P(y,z) + (1-y^7)Q(x,z)$ with $\deg P, \deg Q \le 3$. Both plane words are nonzero by nonplanarity of $f$. Let $u, v$ be the weights of the two plane words and $p(z), q(z)$ their restrictions to $x = y = 0$. If $I$ counts common nonzeros and $J$ counts equal nonzeros, then $w = u + v - I - J$ with $I + J \le 16$. Thus $w \ge 64$, with equality only when $u = v = 40$ and $p = q$ is a nonzero constant (so all zero lines are parallel to the intersection, giving invariance).

For $w \le 71$, Theorem~\ref{thm:planar} restricts $\{u, v\}$ to $\{40, 42, 43\}$ or $\{40, 47\}$. The pair $(40, 47)$ cannot reach $71$ since weight $71$ would require $p=q$ constant and nonzero. The affine line factor of the weight-$47$ word must then be parallel to the intersection, whereas its conic has no rational point at infinity (Remark~\ref{rem:planar-configs}), so the conic restricts to degree $2$ there. For $u, v \le 43$:
\begin{itemize}[leftmargin=2em]
    \item If $p\ne q$, then $J\le3$. When $u=v=40$, each restriction is constant or has three distinct roots. If both restrictions are nonzero constants, then $(I,J)=(8,0)$ and $w=72$. Otherwise $I\le5$, giving $w\ge80-5-3=72$. When $(u,v)\ne(40,40)$, one of the two words has weight $42$ or $43$, and at least one of its zero lines meets the intersection line. Thus $I\le7$ and $u+v\ge82$, giving $w\ge82-7-3=72$.
    \item If $p = q$ of weight $b$, then $w = u + v - 2b$. For $(40, 40)$, $b \in \{0, 5, 8\}$ gives $w \in \{80, 70, 64\}$. If one weight is $40$ and the other exceeds $40$, $b \le 5$ gives $w \ge 72$. For $(42, 42)$ and $(43, 43)$, $b \le 7$ leaves only $w = 70$. For $(42, 43)$, $w = 71$ requires $b = 7$, impossible since a one-root restriction of a triangle has degree $2$, whereas that of a parallel pair plus transversal has degree $1$ and that of three concurrent lines has degree $3$.
\end{itemize}
Hence no weight in $R_8$ occurs on two planes, and any nonplanar word of weight at most $64$ has weight $64$ and is direction-invariant.

\medskip
\noindent\textbf{Step 3: $s = 6$ occupied planes.}
Here $d = 8$, and noncollinear slices have weight at least $12$, so a line slice exists.
\begin{itemize}[leftmargin=2em]
    \item If the common degree-$8$ part is nonzero, Lemma~\ref{lem:leading-func} gives all line slices weight $7$ and a common direction $y$; comparing coefficients of $x^7y$, $x^6y$, and $x^7$ puts them in the form $D = (1-x^7)y$ after an affine shear. If $k$ slices have $g_t - D$ independent of $y$, each of the other $6 - k$ slices of residual $y$-degree $j$ contributes at least $(k + j - 1)(8 - j) \ge 7k$ off $x = 0$, giving $w \ge 7k + 7k(6-k)$. For $k = 1$, augmenting the five noncollinear slices at infinity gives $w \ge 7 + 5 \cdot 13 = 72$. For $k = 3, 4$, $w \ge 84$. For $k=5$, $w\le71$ rules out any extra full fiber on the five special slices, so two planes contain the support (Step~2). For $k=6$, $x=0$ has $42$ points and any exterior point adds at least $32$ by~\eqref{eq:exterior}. For $k=2$, the two marked slices and the four remaining slices account for at least $2\cdot7+4\cdot14=70$ points. Each remaining slice must have $j=1$, since $2\le j\le5$ gives at least $18$ off-axis points and $j=6$ gives at least two additional on-axis points. The $14$ off-axis points come from two nonconstant affine fibers of weight seven each. A third such fiber, an additional nonzero constant fiber, or a nonzero affine fiber on the axis would contribute at least seven more points. The marked slices cannot contribute any additional full fiber either. Since $w\le71$, we obtain $w=70$.
    \item If the degree-$8$ part vanishes, line slices have weight $8$ and noncollinear slices at least $14$, so at least $3$ line slices occur. Their degree-$7$ parts form a vector polynomial in $t$ of degree at most $1$; by independence of three directional evaluations (Lemma~\ref{lem:leading-func}), $k \ge 3$ slices are independent of a common direction $y$. Thus $w \ge 8k(7-k) \ge 80$ for $k < 6$, and $k = 6$ gives direction-invariance.
\end{itemize}

\medskip
\noindent\textbf{Step 4: Directions of degree $e = \deg_y f \le 6$.}
If $a$ is the weight of the leading coefficient in $y$ on the quotient plane, then $w \ge (8 - e)a$.
\begin{itemize}[leftmargin=2em]
    \item $e = 0$: $f$ is $y$-invariant; $w < 64$ forces a collinear base.
    \item $e = 1$: If the leading coefficient is noncollinear, $a \ge 10$ forces $a = 10$ and $w = 70 + 8b$ ($b \ge 0$). If collinear, its $\ge 6$ points give $\ge 42$ points in one plane, and~\eqref{eq:exterior} rules out exterior points.
    \item $e = 2$: The leading coefficient has weight $\le 11$ and order-$5$ moments, so it is collinear with $\ge 7$ points, giving $\ge 42$ points in one plane.
    \item $e = 3$: A collinear coefficient gives $\ge 40$ points in one plane (forcing planarity by~\eqref{eq:exterior}). Otherwise $a=14$ on two lines by Lemma~\ref{lem:couvreur}(ii) at order $6$. The fourteen fibers already contain at least $70$ points. Any additional fiber has at least six points, so two planes contain the entire support (Step~1 or~2).
    \item $e = 4$: $a = 16$ on two parallel lines, leaving room for at most one extra fiber (so $s \le 3$, Step~1).
    \item $e = 5$: $a \ge 24$, so $w \ge 72$.
    \item $e = 6$: $a \in \{32, 35\}$. Weight $32$ gives four parallel lines and at most two extra fibers ($s \le 6$). Weight $35$ gives $w\in\{70,71\}$ and allows no extra fibers, each of which would weigh at least three. It suffices to exclude $w=71$. In this case, the $29$ zeros form either three parallel lines and a transversal ($s \le 5$) or four concurrent lines (sending one empty plane to infinity makes the other three parallel, leaving at most five occupied planes as in Step~1).
\end{itemize}

\medskip
\noindent\textbf{Step 5: Every directional degree equals $7$.}
For quotient coordinates $(t, x)$, the fiber moments
\[
A(t, x) = \sum_{y \in \F_8} f(t, x, y), \qquad B(t, x) = \sum_{y \in \F_8} y f(t, x, y)
\]
satisfy $\deg A \le 3$, $\deg B \le 4$, and $A \ne 0$. Both vanish on any empty row or line slice parallel to $y$, so at most three such rows exist. If $s=8$ and three line slices share direction $y$, let $D_3(t)$ be the product of their three parameter factors. Then $A=cD_3$ and $B=D_3 L$ for a nonzero constant $c$ and an affine function $L$. Subtracting $A\ind_{\{y=L/c\}}$ leaves a word $F$ whose first two fiber moments vanish, so $\deg_y F\le5$. The subtracted word vanishes on the three marked slices, of total weight $h\ge15$. Each of the other $40$ fibers has nonzero sum. A fiber with just one support point agrees with the subtracted word, and one with $b\ge2$ support points contributes at most $b+1\le3(b-1)$ points to $\supp(F)$. Thus $\wt(F)\le h+3(w-h-40)\le63$. By Step~4, $F$ is planar or zero, and $\supp(f)$ lies in the union of its plane and the graph $y=L/c$. This is covered by Step~1 or~2.

For the remaining slice counts, a nonzero slice of degree at most $D$ ($7\le D\le9$) weighs at least $15-D$ if collinear, by~\eqref{eq:dual-dist}, and at least $28-2D$ otherwise, by Lemma~\ref{lem:couvreur}(i) at order $13-D$. If a noncollinear slice has a degree-$D$ functional that is a nonzero multiple of one directional evaluation, adjoining that point at infinity gives an order-$(14-D)$ relation. Its weight before augmentation is therefore at least $29-2D$.

The degree-$D$ parts of a quotient of total degree at most $s+2$ give a vector polynomial in $t$ of degree at most $j=s+2-D$. On $\ell$ marked line slices, each occurring direction accounts for at least $\ell-j$ slices by the interpolation following Lemma~\ref{lem:leading-func}. In particular, if $j=1$, $\ell=3$, and the vector polynomial is nonzero, either the three marked slices share a direction or two have nonzero leading functionals in one direction and the third leading functional is zero. Indeed, two different occurring directions would require at least four slices. In the latter case the affine vector polynomial vanishes at the third parameter, so at every other parameter its value is a nonzero multiple of that same directional evaluation.

\begin{itemize}[leftmargin=2em]
    \item \emph{Case $s = 7$:} Suppose first there is a line slice. If the common degree-$9$ part is nonzero, all line slices share direction $y$, and the empty row leaves at most two such slices. If there is one line slice, then $w\ge6+6\cdot11=72$ by augmentation. If there are two, $A$ is a nonzero multiple of the three zero-row factors, so every fiber of each of the other five slices has nonzero sum. If one of these slices has weight $11$, its augmented relation is supported on two lines by Lemma~\ref{lem:couvreur}(ii). One line is parallel to $y$ because it contains the added point at infinity. The other is transverse, since there is support over all eight $x$-values. By Lemma~\ref{lem:intersecting-planes}, the word on the line parallel to $y$ has degree at most two and at least six support points. The word on the transverse line is nonzero over the seven $x$-values off the first line. If it is nonzero at the intersection, the slice weighs at least $8+6-2=12$. If it is zero there, the slice weighs at least $7+6=13$. Consequently $w\ge2\cdot6+5\cdot12=72$.

    If the degree-$9$ part vanishes, let $D$ be the highest degree of a slice and $\ell$ the number of line slices. For $D=8$, the bound $w\ge7\ell+12(7-\ell)$ forces $\ell\ge3$. If $\ell\ge4$, the degree-$8$ vector polynomial gives at least $\ell-1\ge3$ line slices in one direction, impossible with the empty row. If $\ell=3$, the only remaining case has two degree-$8$ line slices and a degree-$7$ line slice at the zero of the affine vector polynomial. The four noncollinear slices can then all be augmented, giving $w\ge2\cdot7+8+4\cdot13=74$. For $D=7$, $w\ge8\ell+14(7-\ell)$ forces $\ell\ge5$, and the degree-$7$ vector polynomial gives at least $\ell-2\ge3$ line slices in one direction.

    If there are no line slices, the seven slices have weight at least $10$. For $w=71$, six have weight $10$ and one has weight $11$. The two-line interpolation argument following Lemma~\ref{lem:intersecting-planes}, applied to all seven occupied slices, gives either a direction of degree at most three (Step~4) or support on two planes (Steps~1 and~2).

    \item \emph{Case $s = 8$:} For a uniformly random affine plane, its intersection size $X$ satisfies $\E[X] = w/8$ and $\Var(X) = \frac{7w(512-w)}{64 \cdot 511}$. If every plane had $X \ge 8$, then $8 \le X \le w - 56$ would give $\Var(X) \le \frac{7(w-64)^2}{64}$, false for $64 \le w \le 71$. For $w<64$ the mean alone rules out $X\ge8$ on every plane. Once the preceding cases of families with at most seven occupied planes have been handled, every plane is occupied. Choose a plane meeting $\supp(f)$ in at most seven points. Its intersection is collinear by Lemma~\ref{lem:couvreur}(i) at order three. Use its parallel family and take $y$ in the direction of this line.

If the common degree-$10$ part is nonzero, all line slices share direction $y$. Their number $k$ is one or two by the three-line-slice reduction above. They weigh at least five, and the other slices augment at the common point at infinity to order-four relations. Thus the latter have weight at least nine. At weight at most ten, the augmented relation lies on two rational lines by the consequence of Lemma~\ref{lem:couvreur}(ii), one of them parallel to $y$. If both are parallel to $y$, removing the six empty-line factors leaves a quartic with no $y^4$ term, since the shared top part is a multiple of $x^7y^3$. Such a slice has at least ten points and $A_t=0$. For a transverse pair write
\[
f_t=1_{\{x=p_t\}}P_t(y)+1_{\{y=m_t x+b_t\}}Q_t(x),
\qquad A_t=Q_t .
\]
Here $\deg Q_t\le3-k$ by the line-row factors of $A$, and $P_t$ has a fixed nonzero cubic coefficient $\lambda$ from the common leading part. The slice weighs at least $5+(8-\deg Q_t)-2$.

For $k=1$, a nine-point slice exists since $5+7\cdot10>71$. It is transverse and has $\deg Q_t=2$. For $k=2$, every noncollinear slice weighs at least ten and at least five weigh exactly ten. At most one of the six noncollinear slices has $A_t=0$, since $A$ has degree at most three and already vanishes on the two line rows. A transverse ten-point slice has $\deg Q_t=1$. In either case, writing $D_k(t)$ for the product of the line-row factors and $n=3-k$, the coefficient $\alpha=[x^n](A/D_k)$ is a nonzero constant. Thus every noncollinear slice has $A_t\ne0$ and every one weighing at most ten is transverse. Two heavier slices would give at least $5+5\cdot9+2\cdot11=72$ for $k=1$ or $2\cdot5+4\cdot10+2\cdot11=72$ for $k=2$.

Write $A'=A/D_k$ and $B'=B/D_k$. On transverse rows $B'_t=(m_t x+b_t)A'_t$. Comparing the two highest coefficients gives $m_t=m=[x^{n+1}]B'/\alpha$ and $b_t=([x^n]B'-m[x^{n-1}]A')(t)/\alpha$, hence $b_t$ is affine in $t$. The coefficient identity
\[
[x^6y^3]f_t=\lambda p_t+m^4[x^2]A_t
\]
follows by expanding the indicators and also holds on line rows with $A_t=0$. Both coefficients in this identity are affine in $t$, so $p_t$ is affine too. Two fixed planes thus cover all but at most one slice of weight at most twelve. Multiplication by their two equations gives a word of degree at most twelve and weight at most twelve. Since $d(\RM_8(12,3))=24$, the product vanishes and Steps~1 and~2 apply.

    If the degree-$10$ part vanishes, let $D\in\{7,8,9\}$ be the highest slice degree and $\ell$ the number of line slices. By the slice bounds,
    \[
    w\ge(15-D)\ell+(28-2D)(8-\ell).
    \]
    Since $w\le71$, this gives $\ell\ge7,5,3$ for $D=7,8,9$, respectively. For $D=7,8$, at least $\ell-(10-D)\ge3$ line slices share a direction, so the three-line-slice reduction applies. For $D=9$ and $\ell\ge4$, the same conclusion follows from $\ell-1\ge3$. In the remaining case $D=9$ and $\ell=3$, either these three lines share a direction or exactly two have degree nine with the same directional evaluation. In the latter case the third line slice has degree at most eight, and the other five slices are noncollinear with nonzero leading functionals in that one direction. Augmenting each of these five slices yields $w\ge2\cdot6+7+5\cdot11=74$. \qedhere
\end{itemize}
\end{proof}

\subsection{Lifting exclusions to higher dimensions}

\begin{proposition}\label{prop:lift}
For $m \ge 3$, no word in $\mathcal{C}_{8,m}$ has weight in $R_8 = \{65, 66, 67, 68, 69, 71\}$.
\end{proposition}

\begin{proof}
Proposition~\ref{prop:q8-m3} settles $m=3$. Set $q=8$ and $d=64$. Suppose a counterexample $f$ of weight $w\in R_8$ exists in dimension $4$, and assume $S=\supp(f)$ affinely spans $\F_q^4$. Then $d<w\le d+7$.

Any nonzero projection to $\F_q^3$ must be nonplanar: a planar projection of weight $\ge q(q-3)$ lifts to a hyperplane with $\ge q(q-3)$ points of $S$, and~\eqref{eq:exterior} adds $\ge q(q-4)$ points outside, giving $w \ge q(2q-7)=72$, a contradiction.

We show that $\deg_y f = q - 1$ in every direction $y$. Suppose $e = \deg_y f \le q - 2$, and let $c$ be the weight of the leading coefficient in $y$ (a word in $3$ variables of degree at most $2(q-1) + 3 - e$ with vanishing moments through order $q - 5 + e$). Then $(q - e)c \le w \le d + 7$:
\begin{itemize}[leftmargin=2em]
    \item $e = 0$: $q \mid w$, impossible in $R_8$.
    \item $e \in \{1, 2, 3\}$: A collinear leading coefficient has $\ge q - 3 + e$ points, putting $(q - e)(q - 3 + e) \ge q(q - 3)$ points on a hyperplane (contradicting~\eqref{eq:exterior}). If noncollinear, Lemma~\ref{lem:couvreur}(i) gives $c \ge 2(q - 5 + e) + 2$, yielding minimum fiber weight $(q - e)c$ equal to $70,72,70$ for $e=1,2,3$. For $e=1$, the nonzero linear fibers have exactly seven support points and any additional nonzero fiber has eight points. Thus $w\le71$ forces $w=70$, outside $R_8$. For $e = 2$, the bound exceeds $d + 7$. For $e=3$, the bounds $c\ge2(q-2)+2=14$ and $5c\le71$ force $c=14$. The leading coefficient gives a relation of order six on this support. If eight support points are collinear, take a plane containing their line. Multiplying the relation by the plane equation leaves at most six points and order five; by Lemma~\ref{lem:couvreur}(i), the residual relation must vanish. Thus the support is contained in that plane. If no eight points are collinear, no proper subset supports a nonzero order-six relation: a collinear relation needs at least eight points, and a noncollinear one at least fourteen. The support is then minimally dependent, and Lemma~\ref{lem:couvreur}(iii) puts it on a plane conic. In either case its fibers place at least $70$ points on a hyperplane, contradicting~\eqref{eq:exterior}.
    \item $4 \le e \le q - 2$: By~\eqref{eq:dual-dist} and~\cite{Led1}, the first two weights of the leading coefficient are $(16, 21), (24, \cdot), (32, 35)$ for $e=4,5,6$, respectively. Comparing with $\lfloor (d+7)/(q-e) \rfloor$ forces the leading coefficient to have minimum or second weight, hence planar support~\cite[Theorem~2.3]{Led1}, putting $\ge d$ points on a hyperplane.
\end{itemize}

Thus every directional projection to $\F_q^3$ is nonzero and hence has weight $d$ or $d + 6$. Some direction gives weight $d$, since otherwise $w = d + 7$ and at most one pair of points in $S$ collides per direction, impossible as $\binom{d+7}{2} > (q^4 - 1)/(q - 1)$.

Fix a projection of weight $d$. By Proposition~\ref{prop:q8-m3}, its image is supported on $d/q$ parallel full lines, so $S$ has at least $q$ points in each of $d/q$ cosets of a $2$-dimensional subspace $U$. For any direction in $U$ with occupied fiber sizes $n_i$, the projected weight is at least $d$, so $\sum (n_i - 1) \le w - d \le 7$, giving at most $\binom{8}{2} = 28$ colliding pairs per direction. Every pair in $S$ with difference in $U$ belongs to one of the $q+1$ directions of $U$.

The eight selected $U$-cosets with $a_0$ excess points give at least $224 + 8a_0$ pairs, so $a_0 \le 3$ (as $9 \cdot 28 = 252$). Since the first image is constant along the line direction in characteristic $2$, $f$ sums to $0$ on each selected coset; thus a coset of size $8$ cannot be a single full line (which would lose $8 > 7$ points when projected along itself). Hence at most $3$ selected cosets contain a full line (and none has $\ge 15$ points to hold two lines), while unselected cosets hold at most $7$ points total. Thus at most $3$ directions in $U$ contain a full line, while the other $6$ have $n_i - 1 \le 6$ and at most $\binom{7}{2} + \binom{2}{2} = 22$ colliding pairs, totaling at most $3 \cdot 28 + 6 \cdot 22 = 216 < 224$ pairs.

Finally, since $\binom{71}{2}<8^4$, Lemma~\ref{lem:proj} transfers the exclusions to all $m \ge 5$.
\end{proof}

Combining Theorem~\ref{thm:planar} and Propositions~\ref{prop:initial-gap}, \ref{prop:q8-const}, and~\ref{prop:lift} proves Theorem~\ref{thm:small-q} for $q=8$.

\section{Planarity for \texorpdfstring{$q\ge9$}{q >= 9}}\label{sec:large-q}

To prove Theorem~\ref{thm:large-q}, we first establish planarity in three variables and then lift it to higher dimensions. Write $L=L_q$ and $M=q(q-3)$ throughout this section.

\subsection{The case \texorpdfstring{$q=9$}{q = 9} in three variables}\label{sec:planarity-q9}

We show that every word of weight at most $89$ in $\mathcal{C}_{9,3}=\RM_9(11,3)$ is planar.

\begin{proof}
Suppose that $f$ is nonplanar and has weight $w\le89$. For any direction $y$, let $e=\deg_y f$ and let $c$ be the weight of its leading coefficient on the quotient plane. Then $w\ge(9-e)c$, and this coefficient has vanishing moments through degree $4+e$. For $e=0$, its support is noncollinear by nonplanarity of $f$, and Lemma~\ref{lem:couvreur}(i) gives $c\ge10$. For $1\le e\le3$, a noncollinear coefficient gives $w\ge(9-e)(10+2e)\ge96$. A collinear coefficient puts at least $(9-e)(6+e)\ge54$ points in one plane, with at least $45$ more outside by~\eqref{eq:exterior}. For $4\le e\le7$, the minimum distance of $\RM_9(11-e,2)$ gives $w\ge9(9-e)(e-2)\ge90$. Thus $e=8$ in every direction. In particular, in coordinates $(t,x,y)$ the fiber moments
\[
A(t,x)=\sum_{y\in\F_9} f(t,x,y),\qquad
B(t,x)=\sum_{y\in\F_9} yf(t,x,y)
\]
have degrees at most three and four, respectively, and $A\ne0$ for every choice of direction $y$.

Fix a parallel family $t=\mathrm{const}$ with $s$ occupied planes. Call an occupied slice whose support is collinear a \emph{line slice}. The case $s=1$ is planar. Removing the empty-plane factors gives a quotient $g$ of total degree at most $s+2$, with the same slice supports. For $2\le s\le5$, each occupied slice has weight at least $9(7-s)$ by~\eqref{eq:dual-dist}, so $w\ge9s(7-s)\ge90$. Hence $6\le s\le9$.

If three line slices have the same direction $y$, let $P_3(t)$ be the product of their three parameter factors. On each of these slices the restriction along its support line has degree at most three, so $A$ and $B$ vanish there. Thus $A=c_0P_3$ and $B=P_3J$ with $c_0\ne0$ constant and $J$ affine. All other six slices are occupied because $A$ is nonzero on every fiber of each. Subtracting $A1_{\{y=J/c_0\}}$ from $f$ gives a word $F\in\mathcal{C}_{9,3}$ whose first two fiber moments vanish, so $\deg_y F\le6$. The three line slices have total weight $h\ge18$. Among the remaining $54$ fibers, a singleton is removed and a fiber of size $b\ge2$ retains at most $b+1\le3(b-1)$ points. Thus
\[
\wt(F)\le h+3(w-h-54)\le69.
\]
The directional degree bound above implies that $F$ is zero or planar. Hence $f$ is supported on the union of two planes, one of which is the graph $y=J/c_0$. Both planes are needed by nonplanarity of $f$. If they are parallel, the two occupied slices after removing the seven empty-plane factors each have weight at least $45$. If they intersect, Lemma~\ref{lem:intersecting-planes} expresses $f$ as a sum of two nonzero cubic plane words, each of weight at least $54$. At most $18$ points are lost on their common line, so $w\ge90$ in either case.

We may therefore assume that at most two line slices share any given direction. Moreover, for direction $y$, $A$ vanishes on every empty slice and on every line slice of direction $y$. As $\deg A\le3$ and $A\ne0$, the number of such line slices is at most $s-6$.

Let $\ell$ be the number of line slices, and let $d$ be the highest degree of an occupied slice of $g$. If $\ell=0$, the noncollinear bound of Lemma~\ref{lem:couvreur}(i) gives $w\ge s(28-2s)\ge90$. Otherwise $8\le d\le s+2$. Put $j=s+2-d$. The degree-$d$ parts form a vector polynomial of degree at most $j$ in $t$. By the interpolation following Lemma~\ref{lem:leading-func}, if $\ell>j$, some direction occurs on at least $\ell-j$ of these line slices. Indeed a nonzero vector polynomial has at most $j$ zero rows, so at least one of the $\ell$ marked slices has degree $d$. The two bounds on the number of line slices per direction give $\ell\le j+\min\{2,s-6\}$. The line and noncollinear slice bounds of order $15-d$ yield
\[
w\ge (17-d)\ell+(32-2d)(s-\ell).
\]
For $j\ge1$, substituting $\ell\le j+2$ and $d=s+2-j$, with $1\le j\le s-6$, gives lower bounds of $91$, $94$, and $93$ for $s=7,8,9$, respectively. Hence $j=0$.

The degree-$d$ part is now common to all occupied slices, and all line slices have the same direction $y$.

Fix a vector representative $v$ of this direction and let $P_\infty$ be its point at infinity. By Lemma~\ref{lem:leading-func}, the common functional on homogeneous forms of degree $16-d$ is $\lambda\,\mathrm{ev}_v$ for some $\lambda\ne0$. The lower moments vanish on each slice. Giving $P_\infty$ coefficient $-\lambda$ cancels the top moments, since a homogenized test polynomial evaluates there as its degree-$(16-d)$ part evaluated at $v$. Each augmented noncollinear slice is therefore a relation of order $16-d$. Its weight before augmentation is at least $29-2s$ by Lemma~\ref{lem:couvreur}(i).

With $\ell\le\min\{2,s-6\}$, this excludes $s=6$ (no line slice is possible) and gives $w\ge98$ for $s=7$ and $w\ge92$ for $s=8$. For $s=9$, it leaves only $\ell=2$ and $w=89$, with two line slices of weight six and seven noncollinear slices of weight eleven.

Each weight-eleven slice augments to a moment relation of order five and size twelve.

By Lemma~\ref{lem:couvreur}(ii) and its conic consequence, it is supported on two rational projective lines. Both meet the affine chart, since the affine support is noncollinear. At least one passes through $P_\infty$ and therefore has affine direction $y$.

The common degree-eleven part is a nonzero multiple of $x^8y^3$. If both lines are parallel to $y$, removing seven empty-line factors leaves a quartic whose $y^4$ coefficient is zero, since this coefficient would produce an $x^7y^4$ term in the common degree-eleven part. Thus both lines have at least six support points. If the lines intersect, write the slice as a sum of two line words of degree at most three along their lines, by Lemma~\ref{lem:intersecting-planes}. The transverse summand, parametrized by $x$, equals $A(t,x)$ along its line, since the vertical summand sums to zero along $y$. The two line-slice parameter factors divide $A$, so this transverse polynomial has degree at most one. The two lines contribute at least $8+6-2=12$ support points after accounting for their intersection. Both cases contradict weight eleven.
\end{proof}

\subsection{Fiber-moment identities for \texorpdfstring{$q\ge11$}{q >= 11}}

Let $q\ge11$ be a prime power, let $m=3$ and let $f \in \mathcal{C}_{q,3}$ be nonzero with $w = \wt(f) < L$. Since $2q(q - 4) - L = 2q + 1 > 0$ and $q + 2(q - 4)(q - 1) - L = q + 9 > 0$, Lemma~\ref{lem:many-empty} implies that every parallel family has either one occupied plane (so $f$ is planar) or at most two empty planes.

At least one coordinate direction has a nonzero line sum; otherwise $\deg_{x_i} f \le q - 2$ for each $i$, and successive univariate root bounds on the lexicographically leading monomial $(e_1, e_2, e_3)$ with $\sum e_i \le q + 2$ give $w \ge \prod_{i=1}^3 (q - e_i) \ge 2q(q - 4) > L$. Choose such a direction as $z$, write $u = (x, y)$, and set $K = q - 7 \ge 4$. Define the fiber moments
\[
A_i(u) = \sum_{z \in \F_q} z^i f(u, z), \qquad 0 \le i \le K.
\]
Then $A_0 \ne 0$ and $\deg A_i \le 3 + i$. Let $n(u)$ be the number of support points in the fiber over $u$, and define its excess $e(u) = n(u) - 1_{\{A_0(u) \ne 0\}}$.

\begin{lemma}\label{lem:hankel}
As formal polynomials in $\F_q[x, y]$,
\[
H_k := A_0 A_k - A_1 A_{k-1} = 0, \qquad 2 \le k \le K.
\]
\end{lemma}

\begin{proof}
Suppose some $H_k \ne 0$ and choose the minimal such $k$. We first verify that $s(u) := e(u) - (k - 1)1_{\{H_k(u) \ne 0\}} \ge 0$ for every $u \in \F_q^2$:
\begin{itemize}[leftmargin=2em]
    \item If $A_0(u) \ne 0$, set $r = A_1(u)/A_0(u)$. Minimality of $k$ gives $A_i(u) = A_0(u) r^i$ for $0 \le i < k$. If $H_k(u) \ne 0$, subtracting mass $A_0(u)$ at $z = r$ leaves a nonzero weighted set annihilating $1, z, \dots, z^{k-1}$, which has at least $k + 1$ points by the Vandermonde determinant; thus $n(u) \ge k$ and $e(u) \ge k - 1$.
    \item If $A_0(u)=0$ and $k>2$, then $H_2(u)=-A_1(u)^2=0$ by minimality, so $H_k(u)=0$. If $A_0(u)=0$ and $H_k(u)\ne0$, then $k=2$ and $A_1(u)\ne0$. Since the nonempty fiber has sum zero, it has at least two support points. Hence $e(u)=n(u)\ge2$ and $s(u)=e(u)-1\ge1$.
\end{itemize}

Since $\deg H_k \le 6 + k \le q - 1$, we have $\wt(H_k) \ge q(q - 6 - k)$ by~\eqref{eq:dual-dist}, and $(k - 1)(q - 6 - k) - (q - 8) = (k - 2)(q - 7 - k) \ge 0$. Set $T = M + q(q - 8)$, so $L = T + q - 1$. If $\wt(A_0) \ge M + q - 1$, then $w\ge \wt(A_0)+(k-1)\wt(H_k)\ge T+q-1=L$, a contradiction. By Proposition~\ref{prop:initial-gap} and Remark~\ref{rem:planar-configs}, $\wt(A_0) \in \{M, M + 2, M + 3\}$, and $A_0$ is a product of three distinct affine functions.

If $f$ vanishes identically above one zero line $\ell = 0$ of $A_0$, then $\ell$ divides every $A_i$ (as $\deg A_i < q$ and $A_i$ has $q$ zeros on $\ell = 0$), so $\ell^2 \mid H_k$. Then $H_k / \ell$ has the same support as $H_k$ and degree at most $5 + k$, giving $\wt(H_k) \ge q(q - 5 - k)$ and $w \ge T + q > L$.

Thus $f$ is nonzero on the vertical plane above each zero line $\ell = 0$ of $A_0$. On each such plane, $\deg f \le q + 2$, so~\eqref{eq:dual-dist} gives at least $q - 3$ support points. For $k \ge 3$ (or $k = 2$ when $A_1|_{\ell=0} = 0$), $H_k$ vanishes on $\ell = 0$, so these $\ge q - 3$ points contribute directly to $\sum_{u \in \{\ell=0\}} s(u)$. If $k = 2$ and $A_1|_{\ell=0} \ne 0$, then $\deg A_1 \le 4$ implies $A_1(u) \ne 0$ at $\ge q - 4$ points on $\ell = 0$, each having $n(u) \ge 2$ and $s(u) \ge 1$. Across the three zero lines of $A_0$:
\begin{itemize}[leftmargin=2em]
    \item If $\wt(A_0) = M$, the lines are disjoint and contribute $\sum_u s(u) \ge 3(q - 4) \ge q - 1$.
    \item If $\wt(A_0) = M + 3$, one line already supplies $q - 4$ surplus.
    \item If $\wt(A_0)=M+2$, we need $q-3$ surplus. If $k\ge3$, or if $A_1$ vanishes identically on one of the zero lines of $A_0$, a single such line contributes at least $q-3$. Otherwise $k=2$ and all three restrictions of $A_1$ are nonzero polynomials. Any two lines then supply at least $2(q-4)-1\ge q-3$ distinct points with $s(u)\ge1$, since they meet in at most one point.
\end{itemize}
In all cases, $w = \wt(A_0) + (k - 1)\wt(H_k) + \sum_u s(u) \ge L$, a contradiction.
\end{proof}

\subsection{Proof of Theorem~\ref{thm:large-q}}

\begin{proof}[Proof of Theorem~\ref{thm:large-q}]
The case $m=2$ is immediate. For $q=9$, Section~\ref{sec:planarity-q9} establishes the three-variable case. For $q\ge11$ and $m=3$, Lemma~\ref{lem:hankel} implies $A_i = A_0 R^i$ for $0 \le i \le K$ in $\F_q(x, y)$, where $R = A_1 / A_0$. If $R \ne 0$, the $K$-th power of its reduced denominator divides $A_0$; since $K \ge 4$ and $\deg A_0 \le 3$, the denominator is constant. Furthermore, $\deg A_0 + K \deg R \le K + 3$ forces $\deg R \le 1$, so $z = R(x, y)$ defines an affine plane $\Pi$ (including the case $R = 0$).

Over any $u$ with $A_0(u) \ne 0$, a fiber not supported solely at $z = R(u)$ must contain at least $K + 1$ support points by the Vandermonde argument through degree $K$, so $|\supp(f) \setminus \Pi|$ has at most $n(u) \le \frac{K+1}{K} e(u)$ points on that fiber. The same bound holds when $A_0(u) = 0$ or when the fiber is a single point on $\Pi$. Summing over $u \in \F_q^2$ yields
\[
|\supp(f) \setminus \Pi| \le \frac{K + 1}{K} (w - \wt(A_0)) < \frac{q - 6}{q - 7} q(q - 7) = q(q - 6) < q(q - 4).
\]
By~\eqref{eq:exterior}, $\supp(f) \setminus \Pi = \emptyset$, so $f$ is planar.

For all prime powers $q\ge9$ and $m\ge4$, proceed by induction on $m$. Let $f$ be a nonzero word of weight $w<L$. Through any support point of $f$, there are $(q^m-1)/(q-1)>w-1$ lines, so some line meets $\supp(f)$ in a single point. Projecting along this direction via Lemma~\ref{lem:proj} gives a nonzero word in $\mathcal{C}_{q,m-1}$ of weight in $[M, w]$, which is planar by the induction hypothesis. Its preimage is an affine $3$-flat containing at least $M$ points of $\supp(f)$. Any point outside this $3$-flat would force $w \ge M + q(q - 4) > L$ by~\eqref{eq:exterior}. Thus $\supp(f)$ lies in the $3$-flat, and the $m = 3$ case shows it is planar.

By Theorem~\ref{thm:planar}, all planar weights are exactly $\mathcal W_{q,2}$, and every such weight extends by zero to all dimensions $m\ge2$. Since $L_q>q^2$, this gives the claimed equality of spectra below $L_q$.

Finally, for $B \subseteq \F_q$ with $|B| = 4$, the codeword
\[
f(t, x, y) = \Big(\prod_{c \in \F_q \setminus \{0, 1\}} (t - c)\Big) \Big(\prod_{b \in B} (x - b)\Big) \in \mathcal{C}_{q,3}
\]
has weight $2q(q-4)$ and support $\{0,1\}\times(\F_q\setminus B)\times\F_q$, which affinely spans three dimensions. Its extension by zero remains nonplanar in every dimension $m\ge3$. For $q=9$, its weight is $L_9=90$, so the lower bound is attained.
\end{proof}

\begin{remark}
By Proposition~\ref{prop:initial-gap} and Theorem~\ref{thm:planar}, for every $q \ge 7$ and $m \ge 2$, the first eight nonzero weights of $\mathcal{C}_{q,m}$ are $q(q-3)$, $q(q-3)+2$, $q(q-3)+3$, and $[q^2-2q-1, q^2-2q+3]$. For every prime power $q\ge9$, Theorem~\ref{thm:large-q} shows that $[q^2+1,L_q-1]$ is a weight gap. In particular, $[82,89]$ is a gap for $q=9$. For instance, at $q = 11$ ($L_{11} = 131$), $\mathcal{W}_{11,m} \cap [0, 130] = \{0, 88, 90, 91, 120, 121\} \cup [98, 118]$ for all $m \ge 2$, and a nonplanar word of weight $154$ exists for $m \ge 3$.
\end{remark}

\section{Conclusion}\label{sec:Conclusion}
We have determined the complete weight spectra of $\RM_q((m-2)(q-1)+3,m)$ for $q=7,8$ in every dimension $m\ge2$ and settled the conjecture on the fourth nonzero weight for every prime power $q\ge7$.

The main structural conclusion is that, for $q\ge9$, the low-weight spectrum of this family is governed by two-dimensional algebraic and geometric structures, regardless of the ambient dimension. Every codeword of weight strictly less than $L_q$ is planar, and the spectrum in this range coincides with the complete spectrum of $\RM_q(3,2)$. Hence the determination of these weights reduces to the affine zero counts of polynomials of total degree at most three in two variables. The explicit classification of these counts connects the low-weight spectrum to the geometry of plane curves over finite fields.

For $m\ge3$, the minimum weight of a nonplanar codeword is exactly $90$ when $q=9$, so the planarity threshold is sharp in this case. For $q\ge11$, this minimum lies in $[2q^2-10q-1,2q(q-4)]$, an interval of width $2q+1$. Determining the exact minimum nonplanar weight, characterizing the supports that attain it, and extending the complete-spectrum results to further values of $q$ are natural directions for future work. These questions would further clarify the transition from the two-dimensional regime to genuinely higher-dimensional support structures.

\section*{Acknowledgment}

The authors would like to thank the financial support from the National Natural Science Foundation of China (Grant 62172230). We also thank the anonymous reviewers, whose comments helped improving the paper.

\section*{Data Availability}

All proofs and explicit constructions supporting the findings of this study are contained within the article.

\end{document}